\documentclass[12pt]{article}
\usepackage[width=6in, height=8in]{geometry}
\usepackage{amsthm,amsmath,amsfonts,amssymb}
\usepackage{xcolor}
\usepackage{enumerate}
\usepackage{hyperref}
\usepackage{graphicx}

\usepackage{tikz}
\usetikzlibrary{arrows.meta}

\newcommand{\bra}[1]{\langle #1 |}
\newcommand{\ket}[1]{| #1 \rangle}
\newcommand{\braket}[2]{\langle #1 | #2 \rangle}

\newtheorem{theorem}{Theorem}

\newtheorem{lemma}{Lemma}

\newtheorem{proposition}{Proposition}

\newcommand{\etal}{{\em et al.}~}

\newcommand{\bigO}{\mathcal O}

\newcommand{\C}{\mathbb{C}}

\title{Dynamic Quantum Walk Extension using Perturbed Rooted Products}
\author{Addison Ballif}
\date{\today}
\begin{document}
\maketitle

\abstract{We study the unitary time evolution of a single-excitation state by a Hamiltonian whose corresponding graph is a rooted product. Given a finite graph we show how to construct a larger graph which has a subspace whose time evolution approximates the time evolution of the original graph. Many of the useful time evolution phenomena are rare, but this gives us a way to produce a larger class of graphs from rare examples, and the larger graph created is sparse. 

Our method uses a set of weakly weighted edges. We give an asymptotic description as the edge perturbation goes to zero, an analytic description describing how the result holds for nonzero weights, and a numerical investigation demonstrating how the quality of the approximation degrades as the weight becomes less weak. }

\section{Introduction}

There are many physical systems whose quantum mechanical Hilbert space is finite dimensional.
Consider a Hamiltonian that is quadratic in lowering and raising operators which are defined on a finite lattice
$$ \hat H = \sum_{i,j} c_{ij} \hat a_i^\dagger \hat a_j.$$
A key example of such a Hamiltonian is the $XY$ model for interacting spin systems, where $\hat a_i$ and $\hat a_i^\dagger$ are taken to the Pauli lowering and raising operators at location $i$ on a finite lattice.
If we define the matrix $A$ whose $ij$th entry is $c_{ij}$ to be the adjacency matrix of a weighted graph, then the restriction of $\hat H$ to this one-excitation subspace turns out to be the adjacency matrix $A$ of the graph \cite{Chaves2023}. 
Thus for systems of this form we can study the physics from the perspective of the graph and its adjacency matrix defined on $\C^n$.

The task of transferring quantum information across a network of coupled spins has been an important application of such a system. 
The pioneer researcher on this problem was Bose \cite{PhysRevLett.91.207901}.
Initially studied on a chain graph $P_n$, the question was whether or not there exists a time $t$ such that the natural Hamiltonian evolution moves a vertex state at one end of the chain to the vertex state at the other. More formally, we say there is \textit{perfect state transfer} from a vertex state $\ket a$ to a vertex state $\ket b$ at time $t$ if 
$$ | \bra b e^{- i t A} \ket a | = 1$$
where $A$ is the adjacency matrix of the graph $G$. 
Since this definition holds for an arbitrary graph $G$, this problem acquired attention from the algebraic graph theory community.
Looking for such a phenomenon yielded algebraic insights about the graph itself \cite{GODSIL2012129}.
Later came classifications of other related phenomenon, such as \textit{fractional revival} by Chan \etal in \cite{CHAN201986} or \textit{uniform mixing} in \cite{quantumwalksonthehypercube, Godsil_Zhan_2017, ALCO_2020__3_3_757_0}.

The algebraic graph theory community has had a significant amount to say about such systems. 
For example, it has become clear that most graphs do not have perfect state transfer (including the uniformly weighted chains with more than $3$ vertices) \cite{GODSIL2012129}. 
This has sparked interest in generalizations of perfect state transfer that are easier to find.
The early one was called \textit{pretty good state transfer}. 
We say there is pretty good state transfer between vertex state $\ket a$ and vertex state $\ket b$ if for every $\varepsilon > 0$ there exists a time $t$ such that
$$ | \bra b e^{- i t A} \ket a | > 1 - \varepsilon.$$
The hope was to introduce a margin of error. 
However this doesn't seem to be the most useful definition for engineering purposes. 
To demonstrate this, suppose we want a fidelity of $99\%$. The algebraic graph theory proves the existence of a time, but is not the right tool to provide the time explicitly in terms of numerics.
Proofs giving pretty good state transfer typically invoke the Kronecker approximation theorem, which guarantees the existence of a time without providing it explicitly. 

Other mathematical generalizations are starting to be considered, such as \textit{peak state transfer} studied in \cite{coutinho2026peakstatetransfercontinuous}.
The challenge with finding the right mathematical description is finding one that is free from algebraic rigidity. 
Often results rely on number theoretic conditions on the eigenvalues of the graph. 
But number theoretic conditions can be questionable in a world where exact edge tuning is impossible.

To combat this challenge, Kay and Tamon turned to using perturbation methods and asymptotics to study time evolution generated by a graph \cite{trex}. They showed that given a graph with mild assumptions, we can induce state transfer by adding weak edges of weight $\delta \ll 1$. The state transfer quality is of the form
$$ | \bra b e^{- i \delta t A} \ket a | > 1 - \bigO(\delta),$$
that is, the edge weights can be designed so that the fidelity becomes arbitrarily close to one if the time $t$ is allowed to be on the order of $1/\delta.$ 
They also discuss how such a description gives the system immunity from real world uncertainty. 

Inspired by their results, we give an asymptotic study to a family of graphs known as rooted products. 
A rooted product is a graph construction obtained by starting with a ``base" graph, and attaching copies of another graph, the ``branches," to each vertex of the base graph (see Section \ref{sec:math} for precise definition). 
Rooted products are useful because they provide a way of creating large networks that evolve in a way determined by a smaller known system.
The use of a rooted product was first seen in the context of quantum walks in \cite{acuaviva} as an interesting example of a way to extend a known result about paths, and a variation of that result was given in \cite{ballif2026prettygoodquantumstate}.
These results inspired the generalization given in \cite{ballif2026controllingquantumstatetransfer} showing that if the base graph of a rooted product has perfect or pretty good state transfer by itself, then we can find pretty good state transfer in the branches of the rooted product.  
Taking it further, in \cite{ballif2026generalizedcartesianproduct} it was shown that not only is state transfer extended from the base to the branches, but any quantum walk phenomenon from the base graph can be approximated in the branches. 
However the approximation is only a snapshot; if $U(t)$ is the transition matrix for the base graph at some time $t$, then there exists a time $\tau$ such that a layer of the rooted product approximates $U(t)$. The dynamical evolution before and after is not preserved.

In this work we give a rooted product construction that approximates the transition matrix of the base graph not only in the ``snapshot" approximation from previous works but a dynamic approximation. This implies that the time of approximation can be prescribed, unlike that of the ``pretty good" approximations used in earlier works. 
We do this by replacing number theoretic weights found in earlier works with weak $\delta \ll 1$ weights on key edges of the graph. 
We discuss an asymptotic approximation and numerical study demonstrating the power of the asymptotic result. We also give an analytic alternative to the asymptotic result which provides insight into scalability of the solution.

\section{Mathematical Results} \label{sec:math}

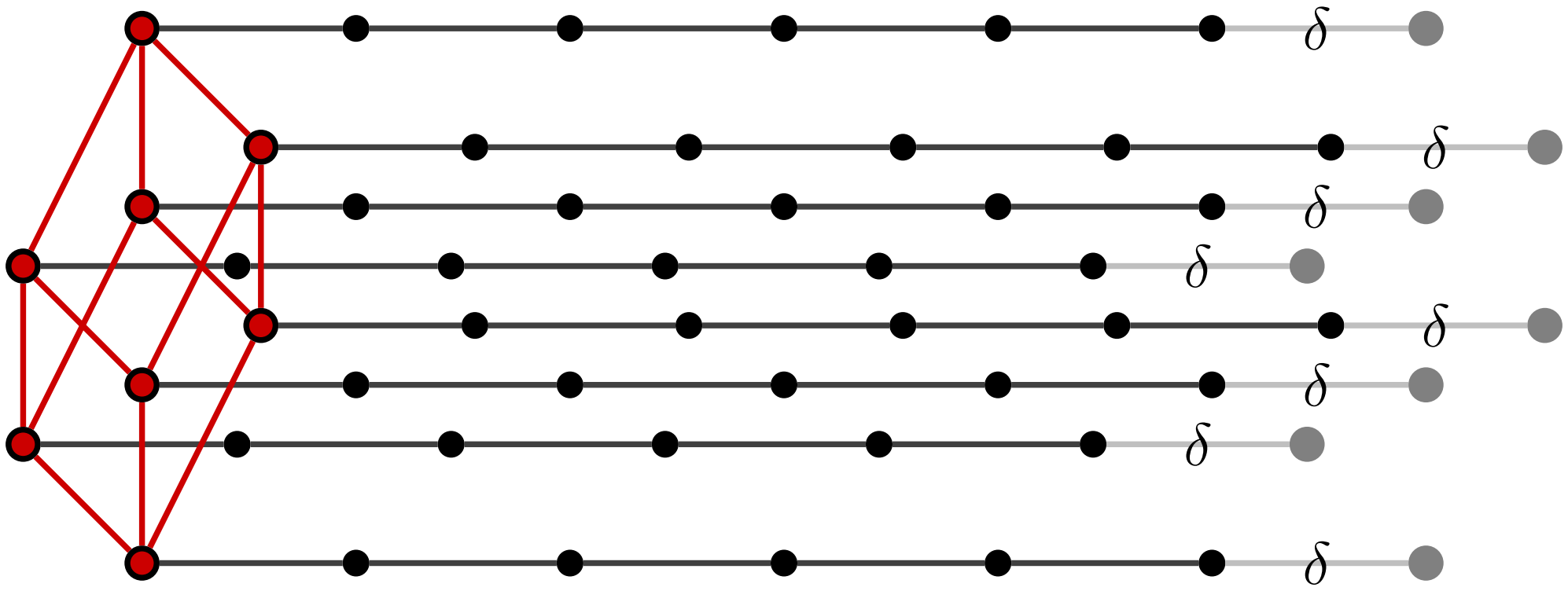
\begin{figure}
\centering
\begin{tikzpicture}[
    scale=1.0,
    line width=1.4pt,
    font=\large,
    vertex/.style={circle, draw, fill=black, inner sep=0pt, minimum size=5pt},
    root/.style={circle, draw, fill=red!80!black, inner sep=0pt, minimum size=7pt},
    loop edge/.style={thick, color=blue!70!black}
]

\foreach \x/\y/\a in {0/0.5/a, -1/1.5/b, 0/2/c, 1/2.5/d, -1/3/e, 0/3.5/f, 1/4/g, 0/5/h} {
    \node[root] (\a0) at (\x, \y) {};
    
    \foreach \n [remember=\n as \prev (initially 0)] in {1,...,6} {
      \ifnum\n=6 
	\node[vertex, color=gray, minimum size=7pt] (\a\n) at (\x + 1.8*\n, \y) {};
	\draw[lightgray] (\a\prev) -- (\a\n) node[midway, black] {$\delta$} \else
        
	\node[vertex] (\a\n) at (\x + 1.8*\n, \y) {};         
	\draw[darkgray] (\a\prev) -- (\a\n) \fi;
    }
  }

\draw[color = red!80!black] (a0) -- (b0) -- (f0) -- (d0) -- (a0);
\draw[color = red!80!black] (c0) -- (e0) -- (h0) -- (g0) -- (c0);
\draw[color = red!80!black] (a0) -- (c0);
\draw[color = red!80!black] (b0) -- (e0);
\draw[color = red!80!black] (f0) -- (h0);
\draw[color = red!80!black] (d0) -- (g0);

\end{tikzpicture}
\caption{The rooted product with the 3-cube as the base and $P_7^\delta$ as the branches. This graph is a candidate for Theorem \ref{theo:weak_tips}, and this graph as well as its relatives with different path lengths are among those simulated in the numerical results. The base graph is drawn in red, and the outer layer is distinguished by the gray vertices.}
\label{fig:rooted_product_q3}
\end{figure}

Let $X$ and $Y$ be two graphs. Choose a vertex $r$ of $Y$ to be the root.
We define the rooted product $X \circ Y$ to be the graph created by making $|V(X)|$ copies of $Y$ and identifying the $i$th vertex of $X$ with the root of the $i$th copy of $Y$. 
We call $X$ the base graph, and we call $Y$ the branches. 
Graphs of this form have a grid structure; if $x$ is a vertex in $X$ and $y$ is a vertex in $Y$ then $(x, y)$ is a vertex in the rooted product; use $x$ to identify which copy of $Y$ and use $y$ to identify the vertex in that copy. 
The grid structure induces a tensor structure in the states; we can denote the vertex state associated with $(x, y)$ by $\ket x \ket y$.

In our work we consider the special case where the branch graph $Y$ is taken to be the path on $n$ vertices with the modification that one end vertex is the root and the endmost edge on the opposite side is given a weak weight of $\delta$.
An example of a rooted product using this choice of $Y$ is shown in Figure \ref{fig:rooted_product_q3}.  
Since we have several graphs, for a graph $G$ with adjacency matrix $A(G)$, we use
$$U(G, t) = e^{- i t A(G)}$$
to denote the transition matrix associated with $G$. 
We now give the first result of this work: an asymptotic description of $U(X \circ P_n^\delta, t)$ in the limit as $\delta \rightarrow 0$.

\begin{theorem} \label{theo:weak_tips}
Suppose that $n$ is odd, and let $\delta \ll 1$. 
Then at time $\tau = t/\delta^2$ the outer layer of the rooted product $X \circ P_n^\delta$ approximates $U(X, t)$, i.e. for any $a, b \in X$ we have
\begin{equation}
\bra a \bra n U(X \circ P_n^\delta, \tau) \ket b \ket n = \bra a U(X, t) \ket b + \bigO(\delta^2).
\end{equation}
\end{theorem}

The proof is given in Appendix \ref{sec:proof_of_weak_tips}.
This result says that if we have a graph with a known quantum walk that is desirable, then we can use the rooted product to create a larger network with that graph as the base, and the outer layer of that rooted product will have a walk approximately equal to the base graph evolution alone. Doing so creates the same desireable behavior in a subset of vertices whose graph distance is very large. 
A demonstration of this result is given in the next section.

This approximation is a first order approximation meaning the discrepency between the rooted product and the base graph alone are on the order of $\delta^2$. 
The cost is that we have to wait for a time that is on the order of $1/\delta^2$, but the theorem does give the required time explicitly, which is a feature that the ``pretty good" approximations from previous works lack.

\begin{figure}
\centering
\includegraphics[width=0.98\linewidth]{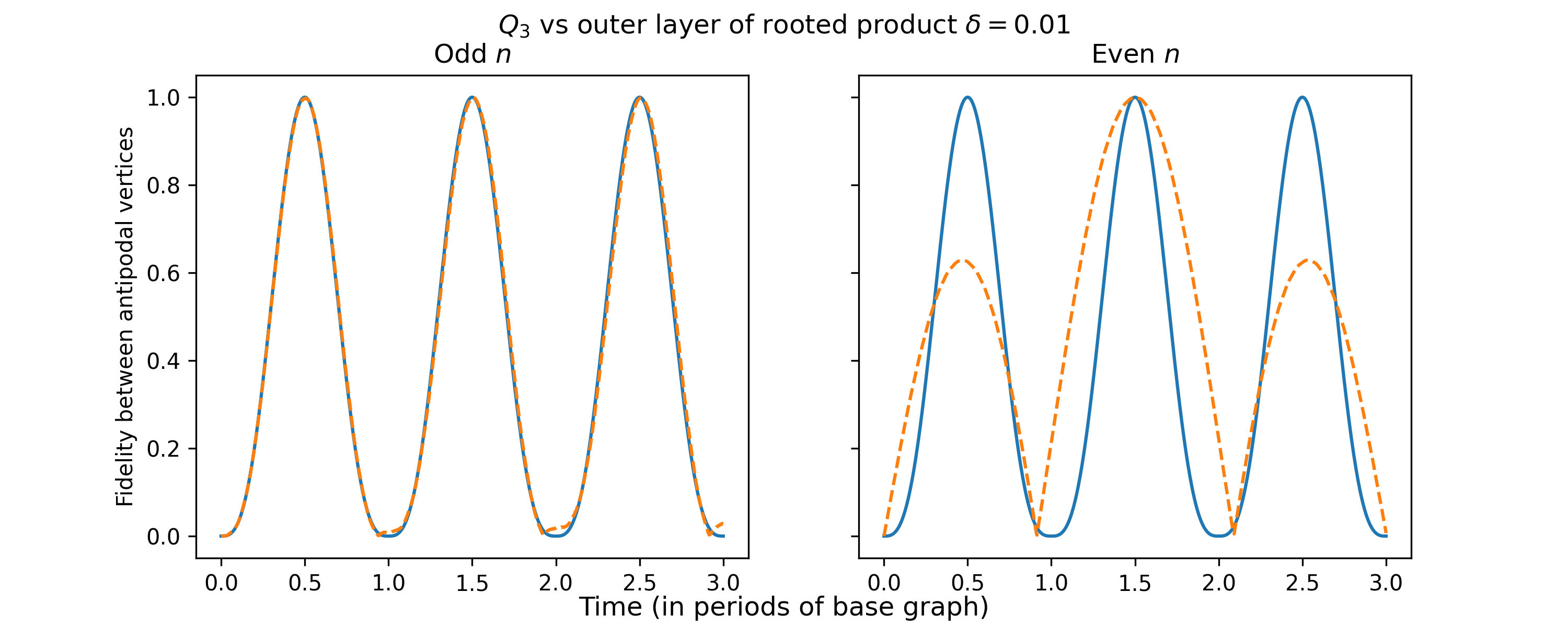}
\caption{The fidelity between antipodal vertices as a function of time on the 3-cube versus the outer layer of the rooted product $Q_3 \circ P_{n}^\delta$ for odd $n$ compared to even $n$.
The figure demonstrates that the behaviour is quite different depending on the parity of $n$. 
This specific figure was computed using $n = 11$ and $n = 12$, though for sufficiently small $\delta$ the graph is the same for any even or any odd.} 
\label{fig:odd_even}
\end{figure}

It is interesting to point out that this behaviour only happens when the length of the path $n$ is odd. 
This is not an artifact of the proof.
When $n$ is even the behavior is different.
To see this, see Figure \ref{fig:odd_even}.
For even $n$ the rooted product is actually approximating time evolution generated by the inverse of the base graph Hamiltonian (see Proposition \ref{prop:eigenvalue_approximation} in Appendix \ref{sec:proof_of_weak_tips}).

Theorem \ref{theo:weak_tips} is proven asymptotically in the limit as $\delta \rightarrow 0$. 
It does not explicitly address what happens when $\delta$ is finite.
For practical purposes it is often assumed that the first order asymptotic approximation is a good estimator when $\delta$ is small with the limitation of the size of $\delta$ checked numerically. We examine this in the next section.  
However since we are dealing with a finite dimensional Hermitian Hamiltonian, in \cite{rellich} it is shown that $U(X \circ P_n^\delta, t)$ is in fact analytic in $\delta$ for some neighbourhood of the origin, guaranteeing that there is a finite value of $\delta$ at which the first order approximation is the first term of the power series. Towards this end, we give a lower bound on the radius of convergence. 

\begin{theorem} \label{theo:analytic_bound}
Suppose that $\delta > 0$ is less than $L/2$ with 
$$ L = \frac{1}{(2 + \| A(X) \|)^{n - 1}}$$
where $\| A(X) \|$ denotes the spectral norm of the base graph.
Then the first order approximation given in Theorem \ref{theo:weak_tips} gives the first two terms of the power series expansion of $\bra a \bra n U(X \circ P_n^\delta, \tau) \ket b \ket n$ in terms of $\delta$. 
\end{theorem}

The size of this bound is actually too small for the approximation in Theorem \ref{theo:weak_tips} to be useful.
The usefulness of this result is not in the fact that it guarantees convergence for certain values of $\delta$ but in the fact that it tells us how $\delta$ must scale if we scale $n$ or $\| A(X) \|$.
We see that as $n$ grows $\delta$ must decrease.

The proof of Theorem \ref{theo:weak_tips} uses elementary nondegenerate perturbation methods, and therefore depends on the size of the spectral gap of the unperturbed system.
The spectral gap of the unperturbed system goes to zero as $n \rightarrow \infty$ which puts a constraint on the size of $\delta$. This limitation is not explicitly addressed by the asymptotic result but is demonstrated by Theorem \ref{theo:analytic_bound}.
In the next section we will demonstrate numerically that this pattern is true. 

\section{Numerical Evidence}

\begin{figure}
\centering
\includegraphics[width=0.98\linewidth]{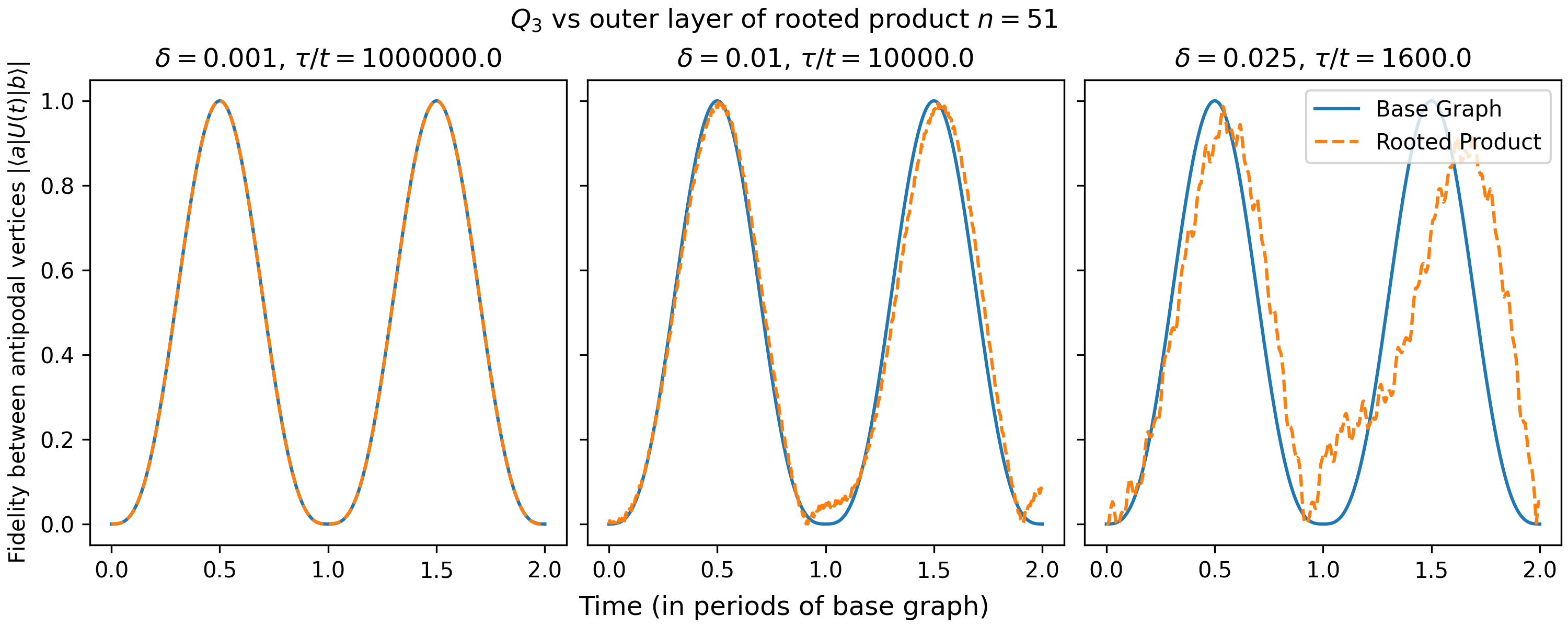}
\caption{The fidelity between antipodal vertices as a function of time on the 3-cube versus the outer layer of the rooted product $Q_3 \circ P_{51}^\delta$. 
The horizontal scale for the rooted product is scaled so that the two curves may be compared as in the theorem. The ratio $\tau/t$ describes how much slower the rooted product evolves compared to the base graph's original speed.} 
\label{fig:fidelity_plot}
\end{figure}

We now give a demonstration of this result numerically. 
Consider the rooted product $Q_3 \circ P_n^\delta$ with the 3-cube $Q_3$ as the base. 
This graph is shown in Figure \ref{fig:rooted_product_q3} for $n = 7$.
The 3-cube is a useful example for a couple reasons.
It is known that the 3-cube has perfect state transfer at time $\pi/2$ between pairs of antipodal vertices.
It is also known that the 3-cube has instantaneous uniform mixing at time $\pi/4$.
Both of these facts make it an example of a graph whose time evolution would be valuable to extend. 
Its time evolution is also periodic with a period of $\pi$, meaning we can measure the time evolution of the rooted product and the base graph in units of base graph periods. 

To simulate the time evolution of this graph numerically, we use the NumPy library to diagonalize the adjacency matrix, and then compute the time evolution using the spectral decomposition. 
We compare the base graph transition matrix $U(Q_3, t)$ with the outer layer of the rooted product transition matrix $U(Q_3 \circ P_n^\delta, \tau)$ with time units scaled so that we can compare the two curves directly. 
One could think of $U(Q_3 \circ P_n^\delta, \tau)$ as the exact solution and $U(Q_3, t)$ as the approximate solution since Theorem \ref{theo:weak_tips} equates the first order approximation with the transition matrix of the base.
Figure \ref{fig:fidelity_plot} shows this comparison for the case when $n = 51$ for three different values of $\delta$.

\begin{figure}
\centering
\includegraphics[width=0.49\linewidth]{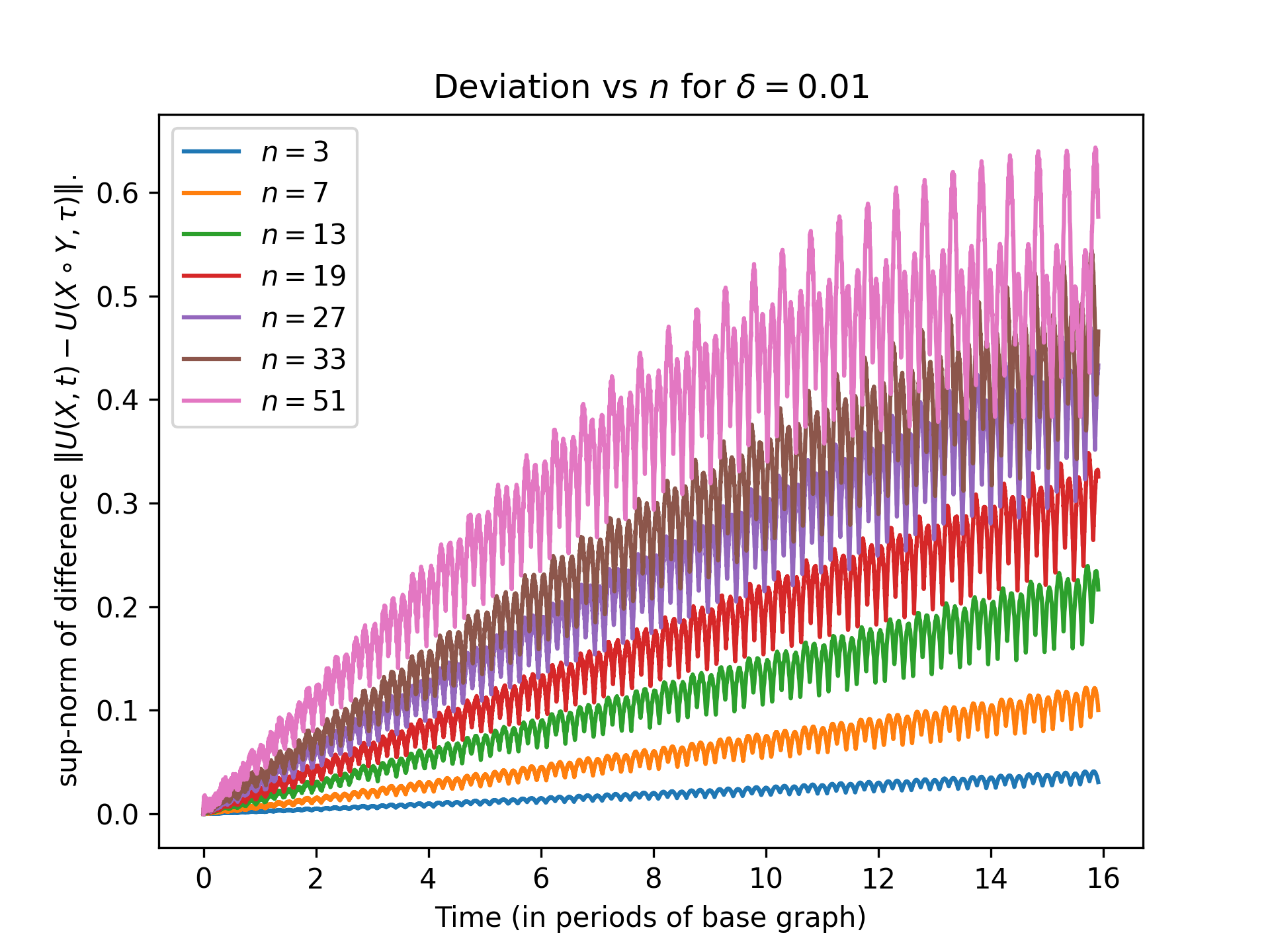}
\includegraphics[width=0.49\linewidth]{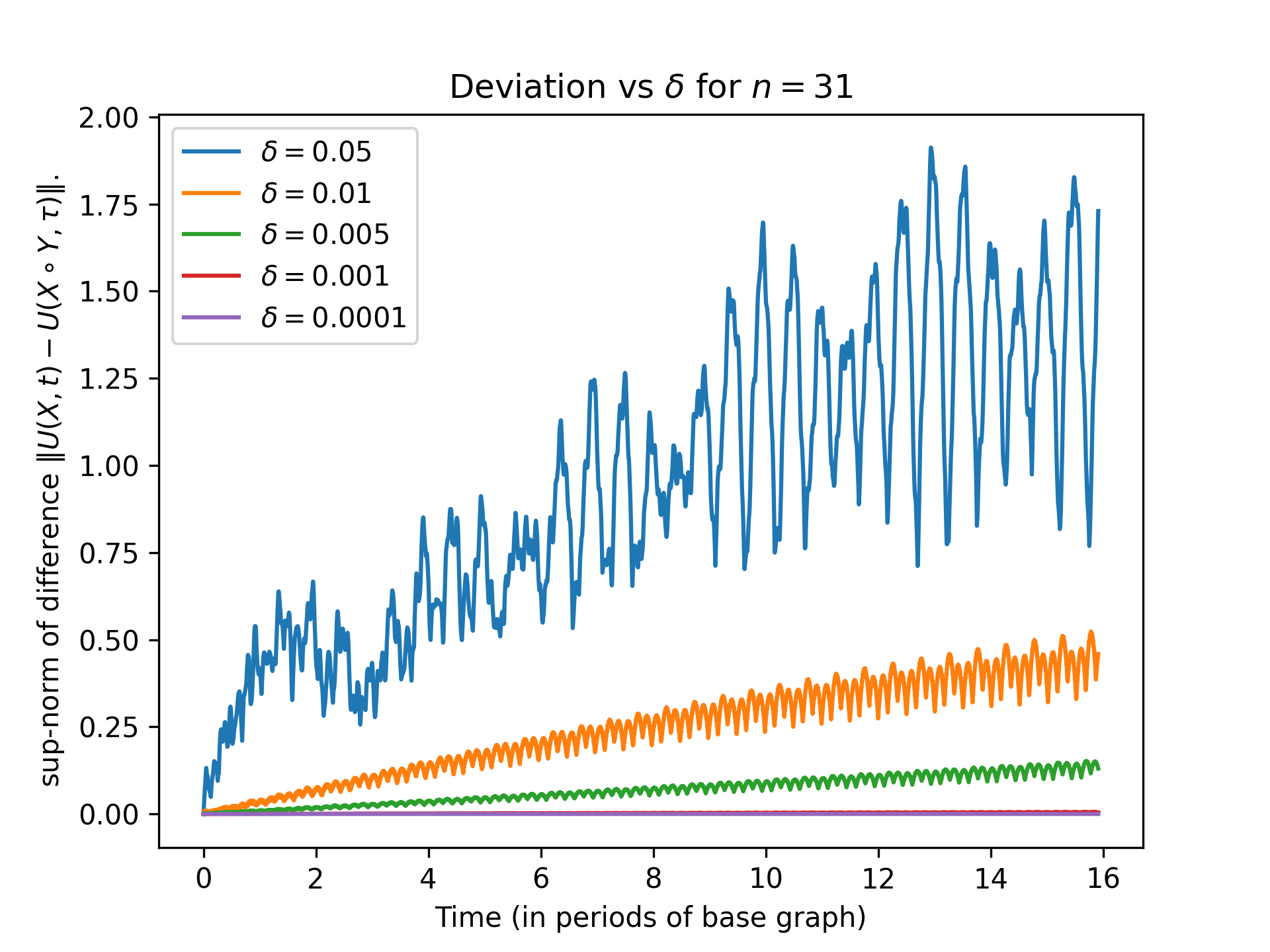}
\caption{The deviation between the 3-cube and its rooted product. The plot on the left shows the deviation as $n$ grows, and the plot on the right shows the deviation as $\delta$ gets smaller.}
\label{fig:deviation_plots}
\end{figure}

As demonstrated by the figure, the fidelity plots match quite nicely for the first couple periods. 
For practical purposes only a single period is necessary. 
This comparison looks at the fidelity between two vertex states, but we can also compare the time evolution more generally. 
One can measure the \textit{deviation} between the outer layer of the rooted product and the base graph via the supremum norm
\begin{equation}
\| U(X, t) - U(X \circ P_n^\delta, \tau) \| = \sup_{a,b \in X} | \bra a U(X, t) \ket b - \bra a \bra n U(X \circ P_n^\delta, \tau) \ket b \ket n |. 
\end{equation}
This measures the worst case error we could get for any given initial and final state.
Figure \ref{fig:deviation_plots} shows how the deviation grows over time as $\delta$ scales for fixed $n = 51$ and as $n$ scales for fixed $\delta = 0.01$.  

Note that as time goes on and $\tau$ stops being on the order of $1/\delta^2$ the approximation becomes worse (the assumption for Equation \ref{eq:t_delta_squared} in Appendix \ref{sec:computing_time_evolution} begins to fail). 
This is likely the primary explaination for why the error grows with time. 

\begin{figure}
\centering
\includegraphics[width=0.6\linewidth]{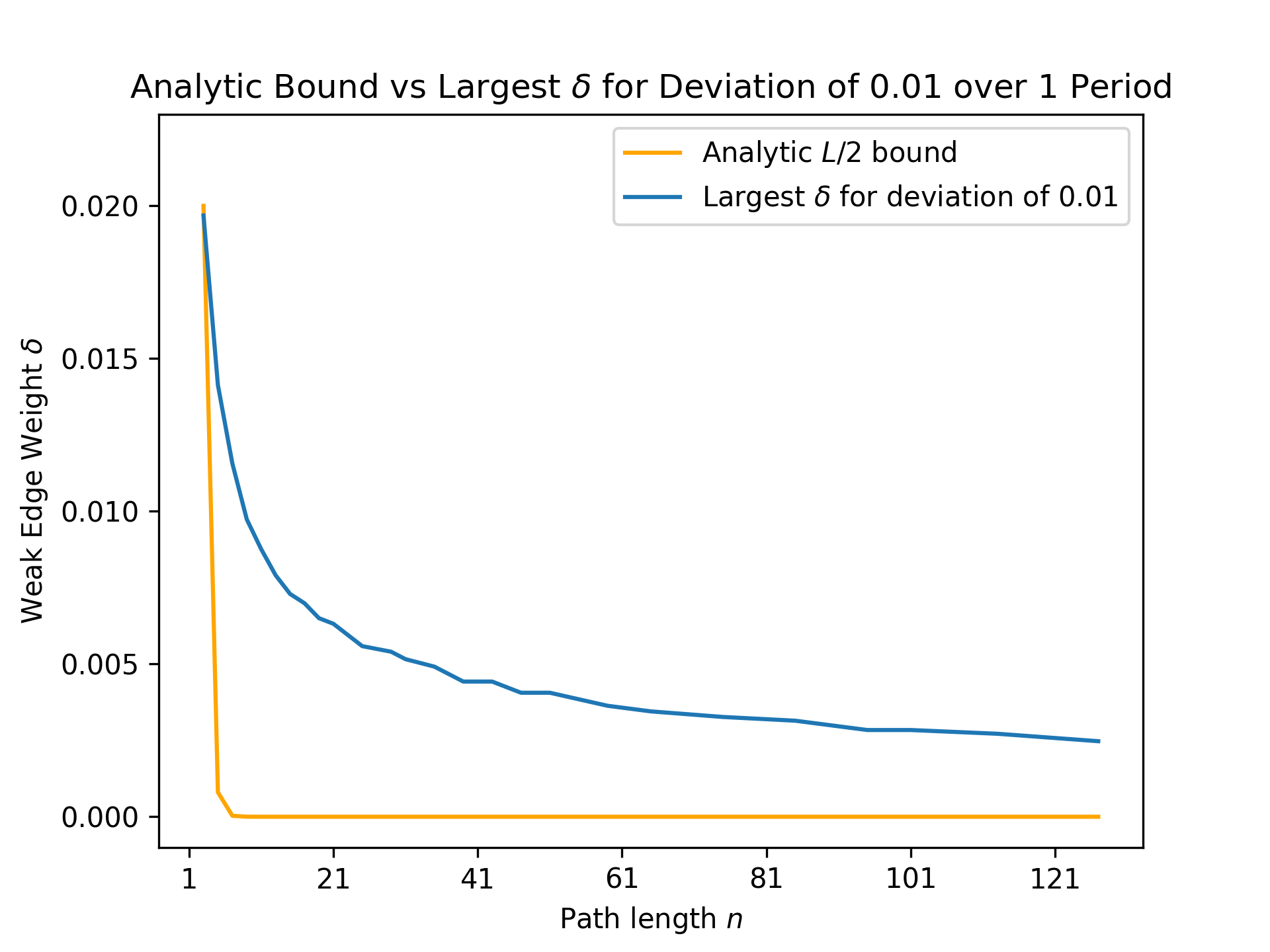}
\caption{A comparison of the bound $L/2$ given in Theorem \ref{theo:analytic_bound} with the largest $\delta$ that produces a maximum deviation of $0.01$ over the course of one base graph period. The figure demonstrates that the bound $L/2$ given in Theorem \ref{theo:analytic_bound} is much too conservative, and that a more practical choice is valid.}
\label{fig:L_vs_delta}
\end{figure}

Figure \ref{fig:deviation_plots} starts to reveal the breakdown of the approximation as $\delta$ becomes too large for a given $n$.
This is consistent with the content of Theorem \ref{theo:analytic_bound} which says that $\delta$ must decrease as $n$ grows.
However it seems that $\delta$ can be much larger than the bound given in Theorem \ref{theo:analytic_bound}. To examine this more closely, we compute the largest value of $\delta$ that produces a maximum deviation of $0.01$ over the course of one base graph period. 
The optimal value of $\delta$ is computed using a midpoint search method.  
Figure \ref{fig:L_vs_delta} shows a comparison of this largest $\delta$ with the bound $L/2$ given in Theorem \ref{theo:analytic_bound} as $n$ grows.
The curve in Figure \ref{fig:L_vs_delta} can give an idea of how small $\delta$ must be for the rooted product of the 3-cube. For path length of $n=11$ choosing $\delta = 0.01$ is sufficiently small to achieve a worst-case deviation of $0.01$.  

\section{Conclusion}

We have given a method for constructing large quantum networks in a predictable way.
As a means to extend desirable quantum time evolution from a smaller system, our method improves upon previous rooted product approximation results by (1) providing an explicit time, (2) giving a dynamic approximation rather than one that approximates a snapshot of the base graph history, and (3) avoiding algebraic rigidity by use of a more flexible approximation scheme (asymptotics).  
We have provided both an asymptotic discussion as well as an analytic bound, and we compared the usefulness of the two solutions via numerical examination.

A downside to our approximation is the long time scale that is required for the approximation to become useful. 
Our numerical results given in Figure \ref{fig:fidelity_plot} show that we can make $\delta$ quite big but the ratio $\tau/t$ gets only as small as $1000$ before the approximation becomes unusable.
Another downside to what we have provided is that the analytic bound is too small to be practical, and the size of $\delta$ from an asymptotic approximation standpoint must be checked numerically. 
Though this not difficult to do, it would be useful to have a prescribed bound that guarantees a safe approximation.
This would require some consideration of how to formulate the notion of ``safe." 

Numerical evidence suggests that moving the $\delta$ weighted edge from the end of the path to the second edge produces an approximation of the form
$$ \bra a \bra {n - u + 1} U(X \circ {P_n^{\delta}}', \tau) \ket b \ket {n - v + 1} = \bra a U(X, t) \ket b \bra u U(K_2, t/\delta^2) \ket v + \bigO(\delta^2) $$
for any $a, b \in X$ and $u, v \in \{ 1, 2 \}$ .
This means that the outer two-layer block matches the Cartesian product of the base with a ``fast" complete graph on two vertices.
This would be a useful extension of our work since it proves a useful way to control the movement of superposition states loaded onto the same branch rather than single qubit states. Since the period of the fast $K_2$ is so much faster than that of the base graph approximation, we can simply quantize the readout time to be a multiple of the $K_2$ period, effectively giving us two layers of this rooted product approximation at the same time. 

Proving this result asymptotically is more difficult than the current result because the approximation layer is no longer a perturbed version of the null space, so our technique used in Proposition \ref{prop:eigenvalue_approximation} is no longer valid. The exact polynomial given in Lemma \ref{lem:Chebyshev} is also more complicated, and it becomes harder to check that the nondegenerate perturbation methods apply.

\section{Acknowledgements}

I would like to thank Christino Tamon and Alistair Kay for the interesting work \cite{trex} that inspired this project. I would also like to thank Ada Chan, Christino Tamon, and Iain Moyles for the many helpful conversations. 

While I am the primary author, I acknowledge that no work is done without inspiration and influence from others. I also acknowledge that in this modern world the influence of AI is not absent from this list, and for me it has been a tool to correct errors and confirm the validity of results and the interpretation thereof.

\appendix
\section{Computing the Time Evolution} \label{sec:computing_time_evolution}

Suppose we have the corrections to the eigenvalues and eigenvectors, how do we use them to compute the time evolution?
The time evolution of a matrix Hamiltonian is described completely by the transition matrix 
\begin{equation}
U(t) = e^{- i t A}.
\end{equation}
If $\{ \theta_r \}$ is the set of eigenvalues of $A$ (with multiplicities) and $\{ \ket{\phi_r} \}$ is a corresponding orthonormal basis of eigenstates then we have
\begin{equation}
U(t) = \sum_r e^{- i t \theta_r} \ket{\phi_r} \bra{\phi_r}
\end{equation}
We might think to approximate the time evolution by using the approximate eigenvalues and eigenvectors for the system. There are a few details we should be careful about.

Suppose that we have $\theta(\delta) = \theta^{(0)} + \delta \theta^{(1)} + \delta^2 \theta^{(2)} +  \bigO(\delta^3).$ 
Now if we approximate $e^{i t\theta(\delta)}$ with just the first couple terms we get
\begin{equation}
e^{i t \theta(\delta)} = e^{i t ( \theta^{(0)} + \delta \theta^{(1)})} + \bigO(\delta^2). 
\end{equation}
This is true but it can be misleading. If we think of $\bigO(\delta^2)$ as the error term, then we must be careful because the other terms as analytic functions contain terms that are on the order of $\delta^2$, but in practice we may not be able to detect them over the $\bigO(\delta^2)$ error term. 
The issue is in the exponential factors. 
One solution would be to expand them and throw away terms that contain $\delta^2$ or smaller. If we do this we get
$$ e^{i t \theta(\delta)} = e^{i t \theta^{(0)}} (1 + i t \delta \theta^{(1)}) + \bigO(\delta^2).$$
Now, we have not been entirely clear; when we performed this expansion we assumed that $t = \bigO(1).$
However when $t$ is on the order of $\bigO(1/\delta)$ then we actually end up keeping the entire expansion corresponding to $\theta^{(1)}$ because the exponent $t \delta \theta^{(1)}$ is no longer small. 
We also keep a term from the expansion for $\theta^{(2)}$. We get
\begin{equation}
e^{i t \theta(\delta)} = e^{i t \theta^{(0)}} e^{i t \delta \theta^{(1)}} (1 + i t \delta^2 \theta^{(2)}) + \bigO(\delta^2).
\end{equation} 
This is the correct equation to use when $t$ is on the order of $1/\delta.$

The extra $\theta^{(2)}$ may seem problematic. 
However notice that when $t \sim 1 /\delta$ we can keep the entire exponential expansion for $e^{i t \theta^{(1)}}$ and each term is $\bigO(1)$. If we only care about a zeroth order solution then we can ignore $\theta^{(2)}$. This is not great when it comes to making error small, but as a asymptotic solution it is useful. 

For this work we will need to go a step further.
When $t \sim 1/\delta^2$ and
$$\theta(\delta) = \theta^{(0)} + \delta \theta^{(1)} + \delta^2 \theta^{(2)} + \dots$$
then 
\begin{equation} \label{eq:t_delta_squared}
e^{i t \theta(\delta)} = e^{i t \theta^{(0)}} e^{i t \delta \theta^{(1)}} e^{i t \delta^2 \theta^{(2)}} (1 + i t \delta^3 \theta^{(3)}) + \bigO(\delta^2).
\end{equation}
Like before, the only way to claim a first order solution is to know the third order correction to the eigenvalue.  
This gives us motivation for finding examples where $\theta^{(3)} = 0$ so we can claim a first order approximation more easily.

\section{Proof of Theorem \ref{theo:weak_tips}} \label{sec:proof_of_weak_tips}

To start we give a general useful property of rooted product graphs.
For a (possibly weighted) graph $G$, let $E_r(G)$ denote the eigenprojector corresponding to the eigenvalue $\theta_r$ (being the eigenprojector and eigenvalue of $G$'s adjacency matrix). 
Also for a graph $Y$ with root $r$ let $Y + \lambda \ket r \bra r$ denote the graph with a self loop of weight $\lambda$ added to the root of $Y$.

\begin{proposition} \label{prop:separation_of_variables}
Let $X$ and $Y$ be graphs with $r$ the root of $Y$. 
Then the spectral decomposition of the rooted product $X \circ Y$ is given by
\begin{equation}
A(X \circ Y) = \sum_{\lambda,\mu} \theta_{\lambda,\mu} E_\lambda(X) \otimes E_\mu(Y + \lambda \ket r \bra r)
\end{equation}
where for each $\lambda \in \operatorname{Sp}(X)$ the eigenvalue $\theta_{\lambda,\mu}$ is an eigenvalue of $Y + \lambda \ket r \bra r.$
\end{proposition}

The labeling $\theta_{\lambda, \mu}$ is intended so that $\lambda$ indexes which branch (with weighted loop) the eigenvalue comes from and $\mu$ labels which eigenvalue from that branch is being referred to. 

\begin{proof}
We use the method of separation of variables. 
The adjacency matrix of the rooted product is given by 
\begin{equation}
A(X \circ Y) = I \otimes A(Y) + A(X) \otimes \ket r \bra r.
\end{equation}
Suppose that we have a vector of the tensor product form $\ket x \ket y$ where $\ket x$ is an eigenvector of $X$ for some eigenvalue $\lambda$ of $X$ and $\ket y$ is an eigenvector of $Y + \lambda \ket r \bra r$ with eigenvalue $\theta_{\lambda, \mu}.$ 
Then we compute
\begin{align*}
A(X \circ Y) \ket x \ket y &= \ket x A(Y) \ket y + A(X) \ket x \ket r \braket{r}{y} \\
&= \ket x A(Y) \ket y + \lambda \ket x \ket r \braket{r}{y} \\
&= \ket x (A(Y) + \lambda \ket r \bra r) \ket y \\
&= \theta_{\lambda, \mu} \ket x \ket y. 
\end{align*}
This shows that $\ket x \ket y$ is an eigenvector of $A(X \circ Y)$, and by counting all the possible combinations of $\ket x$ and $\ket y$ we can show that all of the eigenvectors have this form.
Finally, the expansion in the statement of the proposition comes by starting with rank one projections and combining terms that share the same eigenvalue $\theta_{\lambda, \mu}$. 
\end{proof}

This result says that to compute the eigenvalues and eigenprojectors of the rooted product, we need only look at the branches $Y + \lambda \ket r \bra r$ that have loops added to the root. 
Proposition \ref{prop:separation_of_variables} decouples the graph into a set of smaller graphs.
This is a powerful result for our perturbation problem because although the large graph may have a good amount of degeneracy in the spectrum (if the base graph has degeneracy), this exact diagonalization result reduces the problem to a set of smaller graphs where the degeneracy is removed. Thus we can use non-degenerate perturbation methods to solve the rooted product problem. 

\begin{lemma} \label{lem:nullity_check}
The nullity of $P_n^\delta + \lambda \ket r \bra r$ is 1 for any real $\lambda$ when $\delta = 0$ and $n$ is odd. 
\end{lemma}

\begin{proof}
We must show that $P_{n - 1} + \lambda \ket r \bra r$ has an invertible adjacency matrix. 
It is well know that $P_n$ has an invertible adjacency matrix if and only if $n$ is even.
Thus if $n$ is odd then $P_{n - 2}$ has zero as an eigenvalue. 
Now use strict Cauchy interlacing (see \cite{horn2012matrix}) or the fact that the root vertex is a controllable vertex (see \cite{Godsil2012}) to claim that $P_{n - 1} + \lambda \ket r \bra r$ cannot share any eigenvalues with $P_{n - 2}$, so it cannot have $0$ as an eigenvalue. 
\end{proof}

To prove Theorem \ref{theo:weak_tips} we must find the eigenvalue and eigenvector corrections to the graph $P_n^\delta + \lambda \ket r \bra r$ for each $\lambda$ in the spectrum of $X$.
Since this is a weighted path we can use the theory of orthogonal polynomials to describe the spectrum exactly.

\begin{lemma} \label{lem:Chebyshev}
Let $U_n(x)$ denote the $n$th Chebyshev polynomial of the second kind.
Then for any $\lambda$ in the spectrum of $X$, the eigenvalues $\theta$ of $P_n^\delta + \lambda \ket r \bra r$ satisfy
\begin{equation} \label{eq:eigenvalue_equation_weak_tips}
\delta^2 U_{n - 2}(\theta/2) - \lambda \delta^2 U_{n -3}(\theta/2) = \theta U_{n - 1}(\theta/2) - \lambda \theta U_{n - 2}(\theta/2).
\end{equation}
\end{lemma}


\begin{proof}
For brevity we may write $\theta$ to mean $\theta(\delta).$
By Lagrange polynomial interpolation, we can construct polynomials $q_i(x)$ such that $q_i(\theta)$ gives the $i$th entry of the eigenvector corresponding to $\theta$. Then we have
\begin{equation} \label{eq:polynomial_matrix}
\begin{pmatrix}
\lambda & 1 &  &  \\
1 & 0 & 1 & \\
 & 1 & \ddots & \delta \\
 &  & \delta & 0 
\end{pmatrix} 
\begin{pmatrix}
q_1(\theta) \\ q_2(\theta) \\ \vdots \\ q_n(\theta)
\end{pmatrix}
= \theta 
\begin{pmatrix}
q_1(\theta) \\ q_2(\theta) \\ \vdots \\ q_n(\theta)
\end{pmatrix}.
\end{equation}
By normalizing the eigenvector we can choose $q_1(\theta) = 1$.
Then for $2 \leq i \leq n - 1$ we have $q_{i + 1}(\theta) = \theta q_i(\theta) - q_{i - 1}(\theta)$. (This comes from the $i$th row of the matrix equation.) 
We will show that for $2 \leq i \leq n - 1$ we have
\begin{equation} \label{eq:q2U}
q_i(\theta) = U_{i - 1}(\theta/2) - \lambda U_{i - 2}(\theta/2).
\end{equation}
As $U_0(\theta) = 1$ and $U_1(\theta) = 2\theta$, the first row of Equation \ref{eq:polynomial_matrix} gives us $q_2(\theta) = \theta - \lambda$. Now as an inductive hypothesis suppose that Equation \ref{eq:q2U} holds for $1 \leq i < m$. We compute
\begin{align*}
q_m(\theta) &= \theta q_{m-1}(\theta) - q_{m - 2}(\theta) \\
&= \theta (U_{m - 2}(\theta/2) - \lambda U_{m - 3}(\theta/2)) - (U_{m -3}(\theta/2) - \lambda U_{m - 4}(\theta/2)), \text{by Eq. \ref{eq:q2U},} \\
&= (\theta U_{m - 2}(\theta/2) - U_{m - 3}(\theta/2)) - \lambda ( \theta U_{m - 3}(\theta/2) - U_{m - 4}(\theta/2)) \\
&= U_{m - 1}(\theta/2) - \lambda U_{m - 2}(\theta/2)
\end{align*}
where the last equality comes from the three-term recurrence relation that the Chebyshev polynomials obey. This completes the induction. A similar equation to Equation \ref{eq:q2U} can be found for $q_n(\theta)$ by computing
\begin{align*}
\delta q_n(\theta) &= \theta q_{n - 1}(\theta) - q_{n - 2}(\theta), &\text{by Eq. \ref{eq:polynomial_matrix},} \\
&= \theta (U_{n - 2}(\theta/2) - \lambda U_{n -3}(\theta/2)) - (U_{n - 3}(\theta/2) - \lambda U_{n - 4}(\theta/2)), &\text{by Eq. \ref{eq:q2U},} \\
&= (\theta U_{n - 2}(\theta/2) - U_{n - 3}(\theta/2)) - \lambda (\theta U_{n - 3}(\theta/2) - U_{n - 4}(\theta/2)) \\
&= U_{n - 1}(\theta/2) - \lambda U_{n -2}(\theta/2).
\end{align*} 
Now using the final row of Equation \ref{eq:polynomial_matrix} and expanding $q_{n - 1}(\theta)$ and $q_n(\theta)$ in terms of the Chebyshev polynomials gives the desired result. 
\end{proof}

So far this gives us a polynomial equation whose roots are the eigenvalues exactly. 
However Theorem \ref{theo:weak_tips} restricts its attention to the outer layer of the rooted product.
The outer layer of the rooted product corresponds to the null space of $P_n^\delta + \lambda \ket r \bra r$ when $\delta = 0$ after decoupling the rooted product using Proposition \ref{prop:separation_of_variables}.
This means we only need to consider the eigenvalues such that $\theta_{\lambda, \mu}^{(0)} = 0$.
Additionally, it turns out that $\theta_{\lambda, \mu}^{(1)} = 0.$
To see this, note a standard result from nondegenerate perturbation theory
\begin{equation} \label{eq:standard_eigenvalue_equation}
\theta_{\lambda,\mu}^{(1)} = \bra{\phi_{\lambda,\mu}^{(0)}} W \ket{\phi_{\lambda,\mu}^{(0)}}. 
\end{equation}
The eigenvector $\ket{\phi_{\lambda,\mu}^{(0)}}$ corresponds to the eigenvalue $\theta_{\lambda,\mu}^{(0)} = 0$, and since Lemma \ref{lem:nullity_check} tells us that the nullity of $P_n^\delta + \lambda \ket r \bra r$ is 1 when $\delta = 0$, we know that this eigenvector is supported only on the endmost vertex. 
However $W$ is a coupling between the endmost vertex and its orthogonal compliment, so the braket given in Equation \ref{eq:standard_eigenvalue_equation} will be zero. 
From this we conclude that 
$$\theta_{\lambda,\mu}(\delta) = \bigO(\delta^2).$$ 
Expanding $\theta$ in Equation \ref{eq:eigenvalue_equation_weak_tips} using this gives us a linear equation for the first order problem making it much easier to solve for the next leading order term. This is the content of the next proposition.

\begin{proposition}[Eigenvalue approximation] \label{prop:eigenvalue_approximation}
Let $\lambda$ be in the spectrum of $X$ and let $\theta(\delta)$ be an eigenvalue of $P_n^\delta + \lambda \ket r \bra r$.
Suppose that $\theta(0) = 0$. 
Then if $n \geq 3$ we have
\begin{equation}
\theta(\delta) = \begin{cases}
\lambda \delta^2 + \bigO(\delta^4) &\text{if $n$ is odd,} \\
-\frac{1}{\lambda} \delta^2 + \bigO(\delta^4) &\text{if $n$ is even.}
\end{cases}
\end{equation}
\end{proposition}

\begin{proof}
A known fact about the Chebyshev polynomials of the second kind is that
\begin{equation}
U_n(x) = \sum_{k = 0}^{\lfloor n / 2 \rfloor} \binom{n + 1}{2k + 1} (x^2 - 1)^k x^{n - 2k}.
\end{equation}
Plugging in $\theta/2 = \delta^2 \theta^{(2)}/2 + \delta^3 \theta^{(3)}/2 + \bigO(\delta^4)$ we obtain
\begin{equation} \label{eq:cheby_expanded_version_cases}
U_n(\theta/2) = \begin{cases}
(-1)^{n/2} + \bigO(\delta^4), &\text{if $n$ is even,} \\
\frac{1}{2}(n + 1)(-1)^{(n -1)/2} (\delta^2 \theta^{(2)} + \delta^3 \theta^{(3)}) + \bigO(\delta^4), &\text{if $n$ is odd.}
\end{cases}
\end{equation}
In both cases the expression above is $\bigO(\delta^4)$ since $U_n(\theta/2)$ is a polynomial in $\theta$ and $\theta = \bigO(\delta^2)$, so only even powers of $\delta$ will show up in the expansion.
Equation \ref{eq:cheby_expanded_version_cases} allows us to rewrite Equation \ref{eq:eigenvalue_equation_weak_tips} in terms of the asymptotic expansion of $\theta$.
Then by matching coefficients of powers of $\delta$ we can obtain
$ \theta^{(2)} = \lambda$ and $\theta^{(3)} = 0$ for odd $n$, and for even $n$ we can obtain
$ \theta^{(2)} = -1/\lambda$ and $\theta^{(3)} = 0$.
\end{proof}




An important feature of this approximation is that the leading order term in the expansion of $\theta(\delta)$ is on the order of $\delta^2$, but the next term is on the order $\delta^4$. This feature is essential to giving us a first order approximation because it means we can apply Equation \ref{eq:t_delta_squared} without worrying about the $\theta^{(3)}$ term. If this were not the case, the best we could give was a zeroth order approximation.  

Now that the eigenvalue corrections are known, we turn our attention to the eigenvector corrections. Actually we will show that we do not need to know them.

\begin{proposition} \label{prop:eigenvector_approximation}
Let $G = G_1 \cup G_2$ be the union of two graphs and let $A$ be the adjacency matrix of $G$.
Suppose that $G_1$ and $G_2$ have disjoint nondegenerate spectra.
With the same vertex set, let $W$ be the adjacency matrix of a new graph whose edges connect a vertex from $G_1$ to a vertex from $G_2$.
Then if $E(A + \delta W)$ is an eigenprojector and $a,b$ are two vertices in $G_1$ we have
\begin{equation}
\bra a E(A + \delta W) \ket b = \bra a E(A) \ket b + \bigO(\delta^2).
\end{equation} 
\end{proposition}

This is essentially the consequence of a well know result in nondegenerate perturbation methods: the first order eigenvector corrections are orthogonal to the original eigenspace.

\begin{proof}
Since we are dealing with a nondegenerate eigenspace we have
$$ \bra a E(A + \delta W) \ket b = \braket{a}{\phi(\delta)} \braket{\phi(\delta)}{b}.$$
We start by expanding $\ket{\phi(\delta)} = \ket{\phi^{(0)}} + \delta \ket{\phi^{(1)}} + \bigO(\delta^2)$ in the braket above. We have
\begin{align*}
\braket{a}{\phi(\delta)} \braket{\phi(\delta)}{b} &= \braket{a}{\phi^{(0)}} \braket{\phi^{(0)}}{b} + \delta \left[ \braket{a}{\phi^{(1)}} \braket{\phi^{(0)}}{b} + \braket{a}{\phi^{(0)}} \braket{\phi^{(1)}}{b} \right] + \bigO(\delta^2).
\end{align*}
Our goal is to show that the terms in brackets are both zero.

Since $G_1$ and $G_2$ have disjoint spectra we know that $\ket{\phi^{(0)}}$ has support only on one graph. If $\ket{\phi^{(0)}}$ comes from $G_2$ then we are done, so assume $\ket{\phi^{(0)}}$ is comes from $G_1$. 
It suffices to show that $\braket{a}{\phi^{(1)}} = 0.$

We can compute $\ket{\phi^{(1)}}$ using a standard result in nondegenerate perturbation methods.
Let $\theta(\delta)$ be the eigenvalue corresponding to $\ket{\phi(\delta)}$. 
Then we get
$$ \braket{a}{\phi^{(1)}} = \sum_{s} \frac{\bra{\phi_s^{(0)}} W \ket{\phi^{(0)}}}{\theta(0) - \theta_s^{(0)}} \braket{a}{\phi_s^{(0)}}$$
where the sum is taken over eigenvectors belonging to an eigenvalue different from $\theta(\delta)$.
We have also applied $\bra{a}$ to both sides. 
Now if $\ket{\phi_s^{(0)}}$ comes from $G_2$ the braket with $\bra a$ will be zero, so we only need consider when $\ket{\phi_s^{(0)}}$ belongs to $G_1$. 
However since $\ket{\phi_s^{(0)}}$ belongs to $G_1$ and $W$ only has edges between the two graphs, we see that $W \ket{\phi_s^{(0)}}$ will be zero on all of $G_1$, so the braket in the numerator will be zero. This completes the proof. 
\end{proof}

We are now ready to put the pieces together. 
Assume the conditions of Theorem \ref{theo:weak_tips}.
Note that $\tau$ is on the order of $1/\delta^2$, so Equation \ref{eq:t_delta_squared} will apply.
We compute
\begin{align*}
\bra a \bra n  & U(X \circ Y, \tau) \ket b \ket n \\
&= \sum_{\lambda, \mu} e^{- i \tau \theta_{\lambda,\mu}(\delta)} \bra a E_\lambda(X) \ket b \bra n E_\mu(P_n^\delta + \lambda \ket r \bra r) \ket n, &\text{by Prop. \ref{prop:separation_of_variables},} \\
&= \sum_{\lambda, \mu} e^{- i \tau \theta_{\lambda,\mu}(\delta)} \bra a E_\lambda(X) \ket b \bra n E_{\mu}(P_n^0 + \lambda \ket r \bra r) \ket n + \bigO(\delta^2), &\text{by Prop. \ref{prop:eigenvector_approximation},} \\
&= \sum_{\lambda} e^{- i \tau \theta_{\lambda,0}(\delta)} \bra a E_\lambda(X) \ket b + \bigO(\delta^2)\\
&= \sum_{\lambda} e^{- i \tau \theta_{\lambda,0}^{(2)}} \bra a E_\lambda(X) \ket b + \bigO(\delta^2), &\text{be Eq. \ref{eq:t_delta_squared},} \\
&= \sum_{\lambda} e^{- i (t/\delta^2)(\lambda \delta^2)} \bra a E_\lambda(X) \ket b  + \bigO(\delta^2) \\
&= \sum_{\lambda} e^{- i t \lambda} \bra a E_\lambda(X) \ket b + \bigO(\delta^2) \\
&= \bra a U(X, t) \ket b + \bigO(\delta^2).
\end{align*}
This proves the theorem.

\section{A Lower Bound on the Radius of Convergence}

The previous section gives an asymptotic description of the state transfer in the rooted product as $\delta \rightarrow 0$. 
However since it is known that the asymptotic expansion of the eigenvalues and eigenvectors are not just asymptotic but analytic (shown in \cite{rellich} for example), we can say a bit more.
In this section we give a lower bound on the radius of convergence for values of $\delta$.

We do this by giving an alternate to Proposition \ref{prop:eigenvector_approximation}.
That proposition uses the fact that the eigenvalues have a power series expansion in the asymptotic limit. In this section we bypass the use of this assumption and work with the perturbed eigenvectors directly.

\begin{proposition}
Suppose that $n$ is odd. Let $\lambda$ be any eigenvalue of $X$.
Let $\theta(\delta)$ and $\ket {\Psi(\delta)}$ be the unique eigenvalue and corresponding eigenvector of $P_n^\delta + \lambda \ket r \bra r$ such that $\theta(0) = 0$. 
Let
$$ L = (2 + \| A(X) \|)^{1 - n}.$$
Then if $\delta < L/2$ we have
\begin{equation} \label{eq:theta_bound}
\theta(\delta) < \frac{2 \delta^2}{L}
\end{equation}
and if $\ket y$ is orthogonal to $\ket{\Psi(0)}$ then
\begin{equation} \label{eq:inner_product_bounds}
\braket{\Psi(0)}{\Psi(\delta)} = 1 - \bigO(\delta^2)\hspace{0.5cm}\text{and}\hspace{0.5cm}
\braket{y}{\Psi(\delta)} = \bigO(\delta^2).
\end{equation}
\end{proposition}

\begin{proof}
By Proposition \ref{prop:separation_of_variables} we know that we can restrict our attention to the graph $P_n^\delta + \lambda \ket r \bra r$ with $\lambda$ in the spectrum of $X$.
With a reordering of the basis we get
\begin{equation} \label{eq:bounding_matrix}
\begin{pmatrix}
A & \delta e_{n-1} \\
\delta e_{n-1}^T & 0
\end{pmatrix} \begin{pmatrix} x \\ y \end{pmatrix} = \theta(\delta) \begin{pmatrix} x \\ y \end{pmatrix} 
\end{equation}
with $x \in \C^{n - 1}$, $y \in \C$ and $A$ the adjacency matrix of $P_{n-1} + \lambda e_1 e_1^T$. 
From the last line we obtain $\theta y = \delta e_{n - 1}^T x$. For the first line we obtain
$ x = \delta y (\theta I - A)^{-1} e_{n - 1}.$ Putting these together we obtain
\begin{equation}
\theta = \delta^2 e_{n - 1}^T (\theta I - A)^{-1} e_{n - 1}
\end{equation}
where we have used the fact that $y$ is non-zero since it was $1$ when $\delta = 0$. 
For a matrix $B$ let $\mu_\text{min} = \min \{ |\mu| : \mu \in \operatorname{Sp}(B) \}$ be the least absolute value eigenvalue of $B$.
Now we compute
\begin{align*}
|\theta| &= \delta^2 |e_{n - 1}^T (\theta I - A)^{-1} e_{n - 1}| \\
&\leq \delta^2 \| (\theta I - A)^{-1} \|, &\text{by property of norm,} \\
&\leq \delta^2 \| A^{-1} \| \| (I - \theta A^{-1})^{-1} \|, &\text{by property of norm,} \\
&\leq \delta^2 \| A^{-1} \| \left\| \sum_{k = 0}^\infty \theta^k A^{-k} \right\|, &\text{using Neummann series,} \\
&\leq \delta^2 \| A^{-1} \| \sum_{k = 0}^\infty \| \theta A^{-1} \|^k, &\text{by property of norm,} \\
&= \frac{\delta^2 \| A^{-1} \|}{ 1 - |\theta |\| A^{-1} \|}, &\text{geometric series,} \\
&= \frac{\delta^2}{\mu_\text{min}(A) - |\theta|}.
\end{align*}
Now Lemma \ref{lem:nullity_check} shows that $A$ is invertible. 
Note also that if $\phi(A, t)$ is the characteristic polynomial of $A$ then
$$ \phi(A, t) = \phi(P_{n - 1}, t) - \lambda \phi(P_{n - 2}, t)$$
so $\det(A) = \phi(A, 0) = \phi(P_{n - 1}, 0) = \pm 1$ as $n - 1$ is even.
Therefore we have
\begin{align*}
\mu_\text{min}(A) &= \frac{1}{\prod_{\mu \neq \mu_\text{min}} \mu}, &\text{since $|\det(A)| = 1$,} \\
&\geq \frac{1}{\| A \|^{n - 1}} \\
&\geq \frac{1}{(\| A(P_{n-1}) \| + |\lambda|)^{n - 1}}, &\text{by triangle inequality,} \\
&\geq \frac{1}{(2 + \| A(X) \|)^{n - 1}} \\
&= L.
\end{align*}
This gives us 
\begin{equation} \label{eq:quadratic_theta_bound}
|\theta| \leq \delta^2 / (L - |\theta|).
\end{equation}
Suppose by way of contradiction that $|\theta| \geq L/2$ for some $\delta$. Then by the intermediate value theorem we know there is a $\delta$ such that $|\theta| = L/2$. 
But then Equation \ref{eq:quadratic_theta_bound} gives us $\delta \geq L/2$ which is a contradiction. 
Thus putting $|\theta| < L/2$ into Equation \ref{eq:quadratic_theta_bound} gives Equation \ref{eq:theta_bound}.

It is useful to note that by the previous computations we have
\begin{equation} \label{eq:bound_on_C}
\| (\theta I - A)^{-1} e_{n - 1} \| \leq \frac{1}{\mu_\text{min}(A) - |\theta|} \leq \frac{1}{L - |\theta|} \leq \frac{1}{L - L/2} = \frac{2}{L}.
\end{equation}

We now turn our attention to the eigenvector $\ket{\Psi(\delta)}$. 
Requiring $\ket{\Psi(\delta)}$ to be normalized gives $\| x \|^2 + |y|^2 = 1.$
Let $C = \| (\theta I - A)^{-1} e_{n - 1} \|.$ Then our normalization condition and Equation \ref{eq:bounding_matrix} gives us
\begin{equation}
y = (1 + \delta^2 C^2)^{-1/2}.
\end{equation}
We would like to perform a Taylor expansion on this, but we must check that $\delta C < 1.$
However Equation \ref{eq:bound_on_C} shows that $C \leq 2/L$ and so since $\delta < L/2$ we have $\delta C < 1.$

Now employing our expansion we have
$$ y = 1 - \frac{C^2}{2} \delta^2 + \dots = 1 - \bigO(\delta^2)$$
which proves the first part of Equation \ref{eq:inner_product_bounds}.

Finally, if $\ket z$ is orthogonal to $e_{n}$ then we have
\begin{align*}
\braket{z}{\Psi(\delta)}^2 &= \braket{z}{x}, &\text{since $\braket{e_1}{z} = 0$,} \\ 
&\leq \| \ket z \|^2 \| x \|^2 \\
&= \| \ket z \|^2 (1 - |y|^2) \\
&= \| \ket z \|^2 (1 -(1 - \frac{C^2}{2} + \dots)^2) \\
&= \bigO(\delta^2)
\end{align*}
which gives us the other part of Equation \ref{eq:inner_product_bounds}.
\end{proof}

\bibliographystyle{plain}
\bibliography{references}

\end{document}